\documentclass[11pt]{article}

\usepackage[T1]{fontenc}
\usepackage[utf8]{inputenc}
\usepackage{lmodern}
\usepackage[english]{babel}
\usepackage{geometry}
\usepackage{microtype}
\usepackage{booktabs}
\usepackage{amsmath}
\usepackage{amssymb}
\usepackage{graphicx}
\usepackage{xcolor}
\usepackage{url}
\usepackage[round,authoryear]{natbib}
\usepackage[hidelinks]{hyperref}
\usepackage[htt]{hyphenat}
\usepackage{caption}
\usepackage{tabularx}
\newcommand{\ndcg}{nDCG@10}
\newcommand{\mrr}{MRR@10}
\newcommand{\sig}{$^{*}$}

\title{\textbf{Nostrano: Native Italian Retrieval Data and a Compact Reranker Trained on It}}

\author{Enrico Nello\\
\texttt{nello.enrico@gmail.com}\\
\small \url{https://github.com/enricollen/nostrano}}

\date{\today}

\begin{document}
\maketitle

\begin{abstract}
Most Italian training data for neural retrieval is machine-translated from English,
and almost none of it covers legislation. We present \textbf{Nostrano}, an openly
licensed Italian retrieval dataset generated by a local LLM from 33{,}617 passages of
native Italian text (Wikipedia and national legislation from Normattiva). It has four
subsets: 59{,}815 retrieval queries and 12{,}371 reasoning queries, each with ten hard
negatives scored by an 8B cross-encoder teacher; 7{,}571 three-turn conversations with
full rewrites; and 9{,}996 queries with graded relevance judgments over ten candidates.
The whole pipeline ran on one consumer GPU in roughly 135 GPU-hours. The test split
was reviewed in full by an LLM of a different model family, with a human check of its
objections; estimated error rates are 2\% for retrieval, 12\% for reasoning and 27\%
for conversations, and we publish them. In controlled comparisons with the same model,
recipe and number of queries, Nostrano beats the strongest existing Italian training
data (machine-translated) on EU-law retrieval in three model families --- a dense
embedder, a late-interaction retriever and a cross-encoder --- and is on par elsewhere
on Italian law, long documents and general-domain retrieval; an ablation shows that
most of this advantage comes from the curated negatives and teacher scores rather than
from the questions alone. We also release \textbf{Setaccio}, a 135M-parameter Italian
cross-encoder distilled on Nostrano. Evaluated against 19 existing rerankers on identical
candidate lists, it is on par with the best model up to roughly 300M parameters and
2.3$\times$ faster than bge-reranker-v2-m3 on CPU, while models 4--13$\times$ larger
remain ahead. We release the data, the model, the code and an in-browser demo.
\end{abstract}

\section{Introduction}

Retrieval-augmented generation \citep{lewis2020rag} has made passage retrieval and
reranking a component of almost every LLM application, and with it the quality of
retrieval models in languages other than English. For Italian, the training data that
those models learn from is mostly translated. mMARCO \citep{bonifacio2021mmarco}
translates MS MARCO; the Italian split of LightOn's fine-tuning collection
\citep{sourty2026denseon}, the strongest Italian training set we know of, is
machine-translated from English except for a native long-document part. Translation
transfers English topics and English question styles, and it rarely touches the texts
that people actually search in Italian institutions: statutes, decrees and codes.

Synthetic data offers another route. InPars \citep{bonifacio2022inpars},
Promptagator \citep{dai2022promptagator} and SWIM-IR \citep{thakur2024swimir}
showed that an LLM can write the queries for a retrieval training set, and later
pipelines added hard-negative mining and teacher scores for distillation
\citep{lee2024gecko,moreira2024nvretriever,dinzinger2026webfaq2}. Two Italian
resources go part of the way: a synthetic Wikipedia set with two mined negatives per
query \citep{nickprock2026itwiki}, and JuriFindIT \citep{jurifindit2025}, which pairs
expert legal questions with synthetic ones under a non-commercial licence.

This paper asks a narrow question: \emph{at equal model, recipe and size, do
LLM-generated queries over native Italian text, with curated negatives and teacher
scores, train better Italian retrievers than the best translated data?} To answer it
we built Nostrano on a single RTX 3090, with an open-weight generator and an
open-weight teacher, and trained three different model families on it and on the
translated alternative. We also trained a small Italian reranker, Setaccio, which is
both a released model and the most direct test of the dataset's value.

We are explicit about what we do not claim. Nostrano is not the first synthetic
Italian retrieval dataset, and Setaccio is not the first Italian reranker or a new
state of the art: models four to thirteen times larger remain better on general-domain
and practical legal questions. The contribution is a documented resource, a controlled
measurement of what it is worth, and the negative results we found along the way.

\subsection{Contributions}

\begin{enumerate}
  \item \textbf{Nostrano}, a four-part Italian dataset (retrieval, reasoning,
  conversations, relevance decisions) over 33{,}617 native passages from Wikipedia and
  Normattiva, with hard negatives, raw teacher logits, a document-level split and a
  test split reviewed in full. Released under CC BY-SA 4.0 and CC BY 4.0 by source
  (Section~\ref{sec:construction}).

  \item \textbf{A teacher and threshold chosen by measurement}: seven rerankers
  compared against LLM judgments of 6{,}300 query--passage pairs, and a
  false-negative threshold on the teacher's logit margin calibrated on the same data
  (Section~\ref{sec:negatives}).

  \item \textbf{A documented quality audit}: LLM review of the whole test split with
  a human check of the reviewer's objections, and a calibration showing that five
  cheaper reviewers could not replace it (Sections~\ref{sec:quality}
  and~\ref{sec:negative}).

  \item \textbf{Controlled evidence of value}: same model, recipe and number of
  queries against machine-translated data in three model families, with paired
  bootstrap tests and an ablation of the teacher scores (Section~\ref{sec:value}).

  \item \textbf{Setaccio}, a 135M Italian cross-encoder, evaluated with 19 existing
  rerankers on identical candidates, with speed measured under equal conditions and a
  data-versus-recipe control (Section~\ref{sec:setaccio}).
\end{enumerate}

\section{Related Work}

\paragraph{Synthetic data for retrieval.}
InPars \citep{bonifacio2022inpars} and Promptagator \citep{dai2022promptagator}
generate queries for existing passages with few-shot prompting; SWIM-IR
\citep{thakur2024swimir} extends this to 33 languages with a summarise-then-ask
prompt and releases 28M pairs with a data card. Gecko \citep{lee2024gecko} uses an
LLM both to generate queries and to relabel positives and negatives. These works
train on synthetic data without reviewing the training split by hand, which is also
our setting; they differ from ours in using English or Wikipedia-only sources, and
none targets Italian legislation.

\paragraph{Hard negatives and false negatives.}
Mined negatives are often unlabelled positives. RocketQA \citep{qu2021rocketqa}
denoises them with a cross-encoder; NV-Retriever \citep{moreira2024nvretriever}
discards candidates whose score exceeds a fraction of the positive's; RLHN
\citep{thakur2025rlhn} and ARHN \citep{choi2026arhn} ask an LLM to relabel suspected
false negatives as positives, which works better than removing them. LightOn's data
applies the NV-Retriever rule and drops queries with fewer than ten valid negatives
\citep{sourty2026denseon}. We use a margin on the teacher's logits, calibrated
against LLM judgments, and an RLHN-style relabelling for the queries where the margin
removes too many candidates.

\paragraph{Distillation.}
Cross-encoder scores are a standard training signal for retrievers and smaller
rerankers \citep{hofstatter2020marginmse,santhanam2022colbertv2}. We store raw teacher
logits and train with listwise objectives \citep{cao2007listnet}; because the logits
of different teachers have very different ranges, we match the softmax temperature
across teachers before comparing datasets.

\paragraph{Language-specific retrievers and rerankers.}
JaColBERTv2.5 \citep{clavie2024jacolbert} and Ruri \citep{tsukagoshi2024ruri} for
Japanese, PolDense \citep{dadas2026poldense} for Polish and ItColBERT
\citep{nello2026itcolbert} for Italian show that monolingual models trained under a
fixed budget can match multilingual ones several times their size. Ruri's reranker is
the closest precedent for Setaccio: it is trained on a mix of native and synthetic
Japanese data with negatives from BM25 and a dense model fused by reciprocal rank
fusion \citep{cormack2009rrf}. Existing Italian cross-encoders are fine-tuned on
translated MS MARCO data.

\paragraph{Synthetic and LLM-judged evaluation.}
LLMs can produce relevance judgments that agree well with human assessors
\citep{thomas2024preferences,upadhyay2024umbrela}, and fully synthetic test
collections can rank systems reliably, although they tend to be easier than real
queries \citep{rahmani2024synthetic}. Test sets also contain label errors
\citep{northcutt2021labelerrors}, and partial annotations can distort system rankings
\citep{rassin2024dmerit}. These findings shape how we built and how we present our
test split (Sections~\ref{sec:quality} and~\ref{sec:limitations}).

\begin{table}[ht]
\centering
\footnotesize
\setlength{\tabcolsep}{4pt}
\begin{tabularx}{\textwidth}{@{}l>{\raggedright\arraybackslash}Xlll@{}}
\toprule
\textbf{Resource} & \textbf{Source text} & \textbf{Queries} & \textbf{Teacher} & \textbf{Licence} \\
\midrule
mMARCO-it & translated web & translated & -- & non-commercial \\
LightOn-it & translated (native long-document part) & translated & mxbai-large-v2 & not stated \\
it-wiki-synthetic-hn & native Wikipedia & synthetic & -- & Apache-2.0 \\
JuriFindIT & native legislation & expert + synthetic & -- & CC BY-NC-SA \\
\textbf{Nostrano} & native Wikipedia and legislation & synthetic & Nemotron 8B & CC BY-SA, CC BY \\
\bottomrule
\end{tabularx}
\caption{Italian training resources for retrieval: mMARCO-it \citep{bonifacio2021mmarco},
LightOn-it \citep{sourty2026denseon}, it-wiki-synthetic-hn \citep{nickprock2026itwiki}
and JuriFindIT \citep{jurifindit2025}. Nostrano is the only one that
combines native sources, legislation, cross-encoder teacher scores and an explicit
licence that allows commercial use. It also adds reasoning queries, conversations and relevance
decisions (Section~\ref{sec:construction}).}
\label{tab:resources}
\end{table}

\section{Building Nostrano}
\label{sec:construction}

\begin{figure}[t]
\centering
\includegraphics[width=\textwidth]{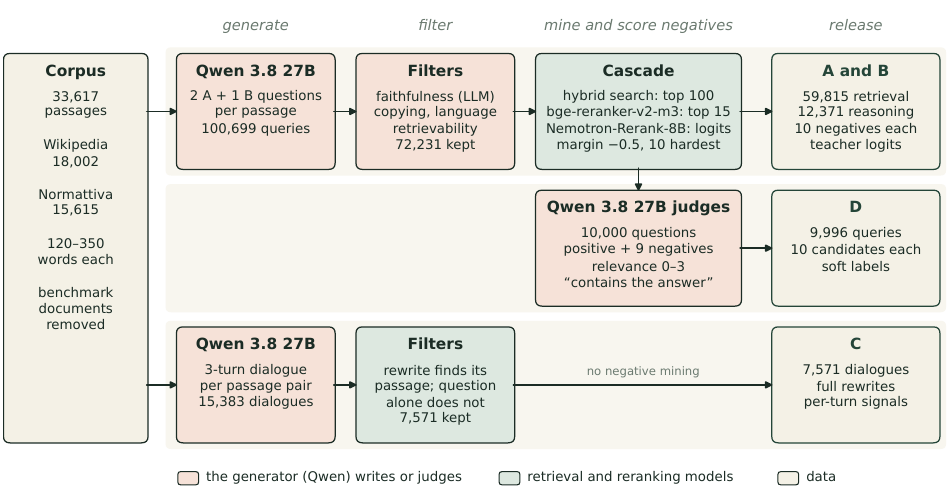}
\caption{The Nostrano pipeline. A and B go through the cascade that mines and scores the
negatives; D is judged by the generator on the mined candidates; C skips negative mining.
All four subsets are split by document, and the test splits of A, B and C are reviewed by
an LLM of another family. Every stage ran on one RTX 3090.}
\label{fig:pipeline}
\end{figure}

Figure~\ref{fig:pipeline} summarises the pipeline; the rest of this section describes
each stage.

\subsection{Corpus}

\textbf{Sources.} Italian Wikipedia (dump \texttt{20231101.it}) and the national
legislation published by Normattiva, the official Italian legislation portal, as
open data under CC BY 4.0: codes, consolidated acts, constitutional laws, legislative
decrees and decree-laws, budget laws, transpositions of EU directives and
regulations, in the version in force when downloaded in 2026.

\textbf{Cleaning and passages.} We normalised Unicode, removed markup, unreadable
tables and bulleted lists, and for legislation the closing formulas (seal, signatures,
registration). We removed non-Italian text and exact and near duplicates (MinHash
\citep{broder1997minhash}), then cut documents at paragraph, article and clause
boundaries into passages of 120--350 words, keeping at most three per document.

\textbf{Benchmark exclusion.} Before generating anything we removed from the corpus
the documents that appear in two of our evaluation benchmarks: 27 legal acts used by
JuriFindIT and 175 Wikipedia articles used by MLDR-it. Section~\ref{sec:contamination}
measures the overlap that remains.

The result is 33{,}617 passages: 18{,}002 from 11{,}318 Wikipedia articles (median
283 words) and 15{,}615 from 6{,}916 legal acts (median 226 words).

\subsection{Generation}

The generator is Qwen 3.8 27B \citep{qwen2026qwen38}, quantised to 4 bits
(\texttt{UD-Q4\_K\_XL}) and served by llama.cpp with 16 parallel requests, with
reasoning disabled and output constrained to a JSON schema. Each call draws one of 14
personas (citizen, municipal clerk, lawyer, accountant, student, journalist, small
business owner, retiree, teacher, researcher, procurement officer, tourist,
enthusiast) to vary style and vocabulary.

\begin{itemize}
  \item \textbf{A, retrieval.} Two questions of different types per passage: a
  specific question, a keyword query or a broad question.
  \item \textbf{B, reasoning.} One question per passage that the passage answers
  through one logical step (implication, application to a concrete case, calculation
  or comparison), with an explanation and a short answer.
  \item \textbf{C, conversations.} For each pair of consecutive passages of a
  document (15{,}383 pairs), three turns. The model first writes the self-contained
  rewrite of each turn, then derives the conversational question by removing what the
  context already says.
\end{itemize}

The model may declare a passage unsuitable; it did so for 8 passages. Section~\ref{sec:pilot}
describes the pilot that fixed these prompts.

\subsection{Filters}

A record is kept only if it passes every filter (Table~\ref{tab:filters}).
\emph{Faithfulness} is judged by the generator itself: it reads the passage and the
question (and the answer, for B) and we read the probability of ``yes'' from its
first output token, keeping records with $P(\text{yes}) \geq 0.5$.
\emph{Retrievability} requires the positive to be in the top 20 of the hybrid search
of Section~\ref{sec:negatives} for A; for B we require it in the top 100 \emph{and} a
lexical overlap with the passage below 0.5, so that B questions cannot be answered by
word matching. C requires every rewrite to retrieve its passage in the top 10, and the
conversational question of turns 2 and 3, alone, \emph{not} to retrieve it in the
top 3.

\begin{table}[ht]
\centering
\footnotesize
\begin{tabularx}{\textwidth}{@{}lrrrX@{}}
\toprule
\textbf{Subset} & \textbf{Generated} & \textbf{Kept} & \textbf{Rate} & \textbf{Largest filters (share of generated)} \\
\midrule
A, retrieval     & 67{,}218 & 59{,}828 & 89.0\% & faithfulness 9.1\%, retrievability 2.3\% \\
B, reasoning     & 33{,}481 & 12{,}403 & 37.0\% & hard retrievability 32.3\%, copied answer 26.2\%, faithfulness 24.1\% \\
C, conversations & 15{,}383 & 7{,}571  & 49.2\% & dependent question 39.1\%, rewrite retrieval 14.8\% \\
\bottomrule
\end{tabularx}
\caption{Yield of the filters. A record can fail several filters. The other filters
(schema, language, length 4--40 words, copying $\geq$70\% of word trigrams from the
passage, near-duplicate queries) each remove less than 1\%. B loses most records
because a question with low lexical overlap often does not retrieve its passage in the
top 100 at all.}
\label{tab:filters}
\end{table}

A contains 30{,}608 keyword queries, 28{,}754 specific questions and only 466 broad
questions, which the generator rarely chose. B contains 4{,}820 implication, 4{,}225
application-to-a-case, 2{,}625 calculation and 733 comparison questions.

\subsection{Hard negatives and the teacher}
\label{sec:negatives}

\textbf{Choosing the models by measurement.} We drew 300 pilot queries (200 A,
100 B) and the positive plus the top 20 candidates of a hybrid search for each, and
had the generator judge all 6{,}300 pairs with the relevance and ``contains the
answer'' prompts of subset D. Against these judgments we compared seven rerankers and
three embedding models (Table~\ref{tab:teacher}). Nemotron-3.5-Rerank-8B
\citep{nvidia2026nemotronrerank} agreed best with the judgments; Qwen3-Reranker-4B
detected false negatives slightly better but belongs to the generator's family, and a
teacher from another family (Nemotron is built on a Ministral base) balances a
pipeline in which the generator, the judge and the mining embedder are all Qwen
models. For first-stage search, Qwen3-Embedding-8B \citep{zhang2025qwen3emb} fused
with BM25 reached a hybrid recall@20 of 0.929 on 2{,}997 pilot queries, against
0.903 for bge-m3 \citep{chen2024bgem3}.

\begin{table}[ht]
\centering
\footnotesize
\begin{tabular}{lcccc}
\toprule
\textbf{Reranker} & \textbf{Agreement} & \textbf{False-negative} & \textbf{False negatives} & \textbf{Pairs/s} \\
 & \textbf{(\ndcg{})} & \textbf{detection (AUC)} & \textbf{among kept 10} & \\
\midrule
Nemotron-3.5-Rerank-8B & \textbf{0.962} & 0.911 & 2.6\% & 7.7 \\
KaLM-Reranker-V1-Large & 0.949 & 0.911 & 2.1\% & 11.8 \\
Qwen3-Reranker-4B      & 0.937 & \textbf{0.936} & 1.1\% & 10.2 \\
KaLM-Reranker-V1-Small & 0.913 & 0.848 & 2.0\% & 41.8 \\
bge-reranker-v2-m3     & 0.907 & 0.805 & 2.5\% & 190 \\
Qwen3-Reranker-0.6B    & 0.893 & 0.880 & 1.1\% & 48.5 \\
KaLM-Reranker-V1-Nano  & 0.840 & 0.747 & 2.2\% & 130 \\
\bottomrule
\end{tabular}
\caption{Teacher selection on 300 pilot queries, against the generator's judgments of
6{,}300 query--passage pairs. Agreement is the \ndcg{} of each reranker's order under
the LLM's graded relevance. The Qwen rerankers may be favoured by sharing the judge's
model family. Speeds on one RTX 3090.}
\label{tab:teacher}
\end{table}

\textbf{The cascade.} At about 7.9 pairs per second, Nemotron could not score 51
candidates for every query on one GPU. We therefore ran the cheap filters of
Table~\ref{tab:filters} first, which left 72{,}231 queries, and used a cascade:
\begin{enumerate}
  \item hybrid search: BM25 with an Italian stemmer and stopwords (bm25s;
  \citealp{lu2024bm25s}) and Qwen3-Embedding-8B, fused with RRF ($k = 60$), top 100;
  \item bge-reranker-v2-m3 scores the positive and the top 50, only to order them;
  \item Nemotron-3.5-Rerank-8B scores the positive and the top 15 of that order.
\end{enumerate}

\textbf{False negatives.} Nemotron's logits are compressed (roughly between $-4$ and
$-1$), so the usual rule of discarding candidates above 95\% of the positive's score
\citep{moreira2024nvretriever} almost never fired. We instead discard every candidate
whose logit is at least the positive's minus a margin, and calibrated the margin on
the 199 non-keyword queries of the selection study, where the LLM judged 55 of 2{,}985
candidates (1.8\%) to be false negatives. A margin of $-0.5$ removes 64\% of them at a
cost of about one candidate per query (precision 0.18); $-0.25$ removes only 29\%,
and $-1$ removes 91\% but discards 4.5 candidates per query. We kept the ten hardest
remaining candidates as negatives and store the teacher's \emph{raw logits} for the
positive and the negatives.

\textbf{Queries with few negatives.} For 1{,}265 queries (290 A, 975 B, almost all on
legislation, where formulaic texts are hard to tell apart) the margin left fewer than
five negatives. Following RLHN \citep{thakur2025rlhn} and ARHN \citep{choi2026arhn},
the generator judged the 16{,}694 discarded candidates: 4{,}352 that contain the
answer became additional positives (with their teacher logits) and the other 12{,}342
returned among the negatives. These queries are flagged and never enter the test split.

\textbf{Outcome.} Nemotron ranks the positive first for 94.9\% of the queries; the
margin discards 0.78 candidates per query; the median gap between the positive and
the hardest kept negative is 0.95 logits; 97.0\% of the records have ten negatives.

\subsection{Decisions (D)}

For 10{,}000 A and B questions (half per source; keyword queries excluded, because
``contains the answer'' needs a question), the generator judges the positive and the
first nine negatives with two prompts. We read probabilities from the answer tokens
instead of sampling: a distribution over relevance grades 0--3, and the probability
that the passage contains the answer. ``None answers'' is computed, not judged, as the
product of $1 - P(\text{contains})$ over the candidates other than the positive. On
the 99{,}068 judged pairs the positive gets grade 3 as the most likely grade in 86.0\%
of the queries, and negatives in 2.0\%; $P(\text{contains}) \geq 0.5$ holds for
92.5\% of positives and 1.8\% of negatives. Splitting each prompt into two messages,
so that the server's prompt cache could reuse the shared prefix of the two judgments
on a hybrid-attention model, raised throughput by 46\% without changing the decisions
(160 of 160 identical on a test sample).

\subsection{Conversations (C)}

Turn-level dependency is hard to capture with one rule. With a strong retriever on a
33k-passage corpus, rare words let many truly context-dependent questions (``And what
financial support did it obtain in 1958?'') retrieve their passage on their own; a
rule requiring them to miss the top 10 kept only 5{,}298 conversations, and we relaxed
it to the top 3 (7{,}571). Following CANARD, QReCC and TopiOCQA
\citep{elgohary2019canard,anantha2021qrecc,adlakha2022topiocqa}, we also annotate
every turn with signals that let users choose their own definition: the rank of the
gold passage when searching with the question alone and with the rewrite, and the
content words the rewrite adds. For the 15{,}142 dependent turns, the question alone
ranks the passage at 4--10 in 16.5\% of cases, at 11--100 in 37.0\% and beyond 100 in
46.5\%; the rewrite adds a median of seven content words.

\subsection{Splits and release}

Splits are by document and shared by the four subsets, so no passage of a test
document is seen in training. Test and dev take about 3\% each, with minimum test
sizes of 500 A, 300 B, 200 C and 300 D queries (Table~\ref{tab:splits}). The dataset
is released in two subsets by licence: \texttt{wiki} under CC BY-SA 4.0 and
\texttt{normattiva} under CC BY 4.0. Records reference passages by identifier, and
negatives can come from the other subset. Every record states its generator, prompt
version and teacher.

\begin{table}[ht]
\centering
\footnotesize
\begin{tabular}{lrrrrr}
\toprule
\textbf{Split} & \textbf{A} & \textbf{B} & \textbf{C} & \textbf{D} & \textbf{Documents} \\
\midrule
train & 56{,}176 & 11{,}632 & 7{,}112 & 9{,}349 & 16{,}947 \\
dev   & 1{,}795  & 375      & 231     & 336     & 529 \\
test  & 1{,}844  & 364      & 228     & 311     & 583 \\
\midrule
total & 59{,}815 & 12{,}371 & 7{,}571 & 9{,}996 & 18{,}059 \\
\bottomrule
\end{tabular}
\caption{Published split sizes. A and B are queries, C conversations, D queries with
ten judged candidates. Of the kept records of Table~\ref{tab:filters}, the queries
flagged for few negatives that fell in test documents (13 A, 26 B, 3 D) are not
released, and the review removed 6 B test records and one D record
(Section~\ref{sec:quality}).}
\label{tab:splits}
\end{table}

\section{Quality}
\label{sec:quality}

\subsection{Pilot}
\label{sec:pilot}

We ran the full pipeline on 1{,}000 passages before the main run. The author reviewed
110 kept records blind: A 40 of 40 correct, B 37 correct and 3 acceptable, C 30 of 30
correct. Precision was high; the problem was yield. Two changes followed. The first
conversation prompt made the model repeat key terms, so only 34\% of dependent turns
missed their passage without context; asking for the rewrite first and then removing
context raised this to 76\%. A blind review of 55 records discarded by a single
filter showed that the faithfulness filter was the only one removing real errors,
while all 14 records discarded by a teacher-consistency filter (positive within 95\%
of the best score) were correct or acceptable; we removed that filter.

\subsection{Test review}

We reviewed every A, B and C test record with an LLM of a family different from the
generator and the teacher, Claude Sonnet 5.5 \citep{anthropic2026sonnet} with
extended reasoning. For each record it reads the query, the positive passage and, for
B, the three hardest negatives, and rates the record correct, acceptable or wrong, with
reasons. A human checked 30 of its rejections (10 per subset) by reading the objection
against the texts: A 10 of 10 well founded; B 7 well founded, 2 partly and 1
unfounded; C 10 of 10 well founded.

\begin{table}[ht]
\centering
\footnotesize
\begin{tabular}{lrrrrr}
\toprule
\textbf{Subset} & \textbf{Reviewed} & \textbf{Wrong (95\% CI)} & \textbf{Corrected} & \textbf{Removed} & \textbf{Published} \\
\midrule
A & 1{,}844 & 39: 2.1\% (1.6--2.9) & 39 & 0 & 1{,}844 \\
B & 370     & 45: 12.2\% (9.2--15.9) & 39 & 6 & 364 \\
C & 228     & 61: 26.8\% (21.4--32.9) & 61 & 0 & 228 \\
\bottomrule
\end{tabular}
\caption{LLM review of the test split, with Wilson 95\% intervals. Wrong records were
corrected by the same model with minimal edits (only facts from the passage, same
positive) and reviewed again; records still wrong were removed. Because the test is a
random sample of documents, these rates also estimate the noise of the unreviewed
train and dev splits.}
\label{tab:review}
\end{table}

The most frequent errors are, in B, an answer or a logical step that does not follow
from the passage, and in C, a rewrite that does not match the question in context or a
turn that does not really depend on the previous ones. A is clean. The rates for B and
C are above the 10\% we had set as a target; we publish them rather than regenerate,
and we recommend using the turn signals to select solid C turns for training.

\textbf{A blind human pass was not a better measure.} Before checking objections, the
author rated 55 test items blind, half of them rejected by the LLM, and found almost
all of them correct. When four of those rejections were checked against the texts,
three were true errors (a wrong year in a rewrite, an answer not derivable from the
passage). A quick human reading misses the kind of errors that a careful reviewer with
the passage at hand finds, so we report the objection check, not the blind pass.

\textbf{D is not reviewed.} The accuracy and calibration of the relevance decisions
are not measured. The only indirect check is that on the test, the generator gives the
positive grade 3 in 87.5\% of the queries and $P(\text{contains}) \geq 0.5$ in
95.5\%. We therefore present D as a resource and a benchmark, not as validated labels.

\section{Does Native Data Help?}
\label{sec:value}

\subsection{Setup}

We compare Nostrano with LightOn's Italian fine-tuning data \citep{sourty2026denseon},
machine-translated from English by an LLM and scored by mxbai-rerank-large-v2. We left
out its MLDR split, because MLDR-it is one of our benchmarks. Both sides use 65{,}787
queries (Nostrano A+B train), each with a positive and ten negatives with teacher
scores. The two teachers' logits have very different ranges (median spread about 1.6
for Nemotron and 7--10 for mxbai), so we divide each by a temperature chosen to give
the positive the same median softmax probability, 0.57 ($T = 0.525$ for Nemotron,
$T = 1.168$ for mxbai).

\textbf{Benchmarks.} Four public Italian benchmarks, \ndcg{}: NanoBEIR-it
\citep{lighton2025nanobeirit}, the Italian translation of 13 small BEIR tasks
\citep{thakur2021beir}, averaged per task (649 queries); NanoMuPLeR-it
\citep{hakari2026nanomupler}, EU legislation with synthetic queries (200 queries,
10{,}000 passages); JuriFindIT \citep{jurifindit2025}, Italian statutes with expert
questions (validation split, 179 queries); and MLDR-it \citep{chen2024bgem3}, long
Wikipedia documents truncated to 512 tokens (200 queries). Every difference is tested
with a paired bootstrap over queries (10{,}000 resamples, stratified by task for
NanoBEIR-it); \sig{} marks a 95\% interval that excludes zero.

\textbf{Model families.}
\begin{itemize}
  \item \emph{Dense embedding}: multilingual-e5-small, a contrastive stage (three
  negatives) followed by KL distillation (ten negatives).
  \item \emph{Late interaction}: ItColBERT \citep{nello2026itcolbert}, one more
  distillation stage with the recipe of its own second phase (PyLate, 11-way lists,
  1 epoch).
  \item \emph{Cross-encoder}: Italian-ModernBERT-base \citep{deepmount2025modernbertit}
  trained with ListNet (Section~\ref{sec:setaccio}).
\end{itemize}

\subsection{Results}

\begin{table}[ht]
\centering
\footnotesize
\setlength{\tabcolsep}{4pt}
\begin{tabular}{llcccc}
\toprule
\textbf{Model} & \textbf{Training data} & \textbf{NanoBEIR} & \textbf{MuPLeR} & \textbf{JuriFindIT} & \textbf{MLDR} \\
\midrule
e5-small (embedding) & none (base model) & 0.533 & 0.804 & 0.448 & 0.408 \\
 & LightOn-it & \textbf{0.554} & 0.793 & 0.488 & 0.453 \\
 & Nostrano   & 0.538 & \textbf{0.851} & \textbf{0.504} & \textbf{0.458} \\
 & \emph{Nostrano $-$ LightOn} & $-0.016$\sig & $\mathbf{+0.058}$\sig & $+0.016$ & $+0.005$ \\
\midrule
ItColBERT (late interaction) & none (ItColBERT) & \textbf{0.555} & 0.933 & 0.485 & 0.403 \\
 & LightOn-it & 0.527 & 0.903 & 0.482 & 0.412 \\
 & Nostrano   & 0.521 & \textbf{0.939} & \textbf{0.502} & \textbf{0.472} \\
 & \emph{Nostrano $-$ LightOn} & $-0.006$ & $\mathbf{+0.036}$\sig & $+0.020$ & $\mathbf{+0.060}$\sig \\
\midrule
ModernBERT-it (cross-encoder) & LightOn-it & \textbf{0.574} & 0.937 & 0.622 & 0.529 \\
 & Nostrano   & 0.572 & \textbf{0.966} & 0.605 & \textbf{0.560} \\
 & \emph{Nostrano $-$ LightOn} & $-0.002$ & $\mathbf{+0.029}$\sig & $-0.016$ & $+0.032$ \\
\bottomrule
\end{tabular}
\caption{Same model, recipe, number of queries and matched teacher temperature; only
the training data changes. \ndcg{}, \sig{} = paired-bootstrap 95\% interval excluding
zero. The cross-encoder rows are the matched-temperature version of Setaccio (v1);
cross-encoders rerank the 50 candidates of Section~\ref{sec:setaccio}, the other
models retrieve from the full corpus. Nostrano wins on EU law in all three families
and is otherwise on par, except a small loss of the embedding model on the general
domain.}
\label{tab:value}
\end{table}

Table~\ref{tab:value} gives the comparison. On EU-law retrieval (NanoMuPLeR-it)
Nostrano is significantly better in every family ($+0.029$ to $+0.058$), and with
ColBERT also on long documents ($+0.060$, 95\% CI $[+0.026, +0.095]$). On Italian
statutes (JuriFindIT) the differences are not significant in either direction. On
the general domain the two datasets are on par, except a small loss with the
embedding model ($-0.016$). That loss is expected: LightOn-it contains translated
training splits of MS MARCO, NQ, HotpotQA, FEVER and FiQA, which are also NanoBEIR
tasks, and it covers task types absent from Nostrano, such as duplicate questions and
argument retrieval.

Against no additional training, fine-tuning e5-small on Nostrano improves the three
domain benchmarks significantly ($+0.047$, $+0.057$ and $+0.050$) and leaves the
general domain unchanged. ItColBERT, already trained on general data, behaves
differently: one more stage on either dataset lowers its NanoBEIR-it score ($-0.035$
with Nostrano, $-0.028$ with LightOn), so the loss comes from the extra stage, not
from the data; with Nostrano it gains $+0.069$ on MLDR-it.

\subsection{Where the advantage comes from}

We repeated the embedding comparison with contrastive training only: 50{,}001 queries
per dataset, two random negatives each, no teacher scores. We also added the other
synthetic Italian dataset built from native Wikipedia \citep{nickprock2026itwiki},
which has exactly two negatives per query.

\begin{table}[ht]
\centering
\footnotesize
\begin{tabular}{lcccc}
\toprule
\textbf{e5-small trained on} & \textbf{NanoBEIR-it} & \textbf{NanoMuPLeR-it} & \textbf{JuriFindIT} & \textbf{MLDR-it} \\
\midrule
nothing (base model) & 0.533 & \textbf{0.804} & 0.448 & 0.408 \\
it-wiki-synthetic-hn & 0.495 & 0.767 & 0.428 & 0.418 \\
LightOn-it           & \textbf{0.554} & 0.764 & \textbf{0.487} & \textbf{0.475} \\
Nostrano             & 0.527 & 0.788 & 0.470 & 0.471 \\
\bottomrule
\end{tabular}
\caption{Contrastive training only (50{,}001 queries, two negatives, no teacher
scores). Nostrano and LightOn-it are on par on the three domain benchmarks (differences
not significant); LightOn-it is better on NanoBEIR-it ($+0.027$\sig). Nostrano beats
the other native synthetic dataset on three benchmarks out of four.}
\label{tab:ablation}
\end{table}

Without teacher scores and with only two negatives, the advantage on EU law
disappears (Table~\ref{tab:ablation}): $+0.024$, not significant. Nostrano is still
better than the other native synthetic dataset on NanoBEIR-it ($+0.032$\sig),
JuriFindIT ($+0.042$\sig) and MLDR-it ($+0.053$\sig), and LightOn-it is the only
training set that significantly lowers the base model on EU law ($-0.041$\sig). We
read this as follows: native questions alone are worth about as much as the best
translated data, and most of Nostrano's advantage comes from its ten curated negatives
and their teacher scores.

\section{Setaccio: A Compact Italian Reranker}
\label{sec:setaccio}

\subsection{Training}

Setaccio is a cross-encoder on Italian-ModernBERT-base
\citep{deepmount2025modernbertit,warner2024modernbert} (22 layers, hidden size 768,
135M parameters, Italian vocabulary of 32k tokens). It is trained on the 65{,}787 A
and B training queries with a ListNet loss \citep{cao2007listnet}: the cross-entropy
between the model's softmax over the positive and ten negatives and the softmax of the
teacher's logits divided by a temperature $T$. We trained two versions:
\textbf{v1} with $T = 0.525$ (median teacher probability of the positive 0.57, the
setting of Section~\ref{sec:value}) and \textbf{v2}, released, with $T = 0.358$
(median 0.80). Both use 16 queries per step (4 queries $\times$ 11 passages, gradient
accumulation 4), learning rate $5\times10^{-5}$ with 10\% warmup and linear decay,
one epoch (4{,}112 steps), 512 tokens and bf16 mixed precision, about 3.2 hours on one
RTX 3090. One epoch was enough: the final training loss of v1 (1.62) covers 96\% of
the distance between a uniform model (2.40) and the teacher's entropy (1.59).

\subsection{Evaluation protocol}

Every reranker reorders the \textbf{same 50 candidates} per query, so differences
come only from the reranker. Candidates are the top 100 of BM25 and the top 100 of
bge-m3, fused with RRF. bge-m3 is deliberately not the embedder used for mining, so
our test candidates are not the lists seen in training. Inputs are truncated to 512
tokens and weights loaded in bf16 for every model. Besides the four public benchmarks
we report Nostrano test A (300 random queries) and test B (364). Both are in domain for
Setaccio and for its teacher and are reported separately from the public mean. We
evaluated every Italian or multilingual reranker we could find up to 1.7B parameters;
models of 4B and more are out of scope.

\subsection{Results}

\begin{table}[ht]
\centering
\footnotesize
\setlength{\tabcolsep}{3pt}
\resizebox{\textwidth}{!}{%
\begin{tabular}{lrccccccc}
\toprule
\textbf{Model} & \textbf{Params} & \textbf{NanoBEIR} & \textbf{MuPLeR} & \textbf{JuriFindIT} & \textbf{MLDR} & \textbf{Public} & \textbf{Test A} & \textbf{Test B} \\
\midrule
\emph{first stage} & & 0.565 & 0.893 & 0.564 & 0.619 & 0.660 & 0.933 & 0.692 \\
Nemotron-3.5-Rerank-1B & 1.6B & \textbf{0.651} & \textbf{0.983} & 0.712 & 0.584 & \textbf{0.733} & 0.980 & \textbf{0.914} \\
llama-nemotron-rerank-1b-v2 & 1.2B & 0.637 & 0.977 & 0.710 & 0.570 & 0.723 & 0.970 & 0.870 \\
zerank-1-small & 1.7B & 0.621 & 0.954 & \textbf{0.725} & 0.569 & 0.717 & 0.978 & 0.871 \\
bge-reranker-v2-m3 & 568M & 0.636 & 0.958 & 0.661 & \textbf{0.593} & 0.712 & 0.980 & 0.826 \\
bge-reranker-v2-m3-italian & 568M & 0.636 & 0.965 & 0.656 & 0.590 & 0.712 & \textbf{0.981} & 0.837 \\
jina-reranker-v3 & 597M & 0.625 & 0.939 & 0.680 & 0.581 & 0.706 & 0.978 & 0.864 \\
mxbai-rerank-large-v2 & 1.5B & 0.628 & 0.952 & 0.683 & 0.534 & 0.699 & 0.930 & 0.787 \\
\textbf{Setaccio v2 (ours)} & \textbf{135M} & 0.567 & 0.968 & 0.624 & 0.551 & \textbf{0.678} & 0.979 & \textbf{0.914} \\
Horizon multilingual-base & 308M & 0.588 & 0.966 & 0.630 & 0.524 & 0.677 & 0.973 & 0.850 \\
Setaccio v1 (ours) & 135M & 0.572 & 0.966 & 0.605 & 0.560 & 0.676 & 0.979 & 0.910 \\
Qwen3-Reranker-0.6B & 596M & 0.601 & 0.950 & 0.651 & 0.472 & 0.669 & 0.930 & 0.775 \\
\emph{control: LightOn-it data} & 135M & 0.574 & 0.937 & 0.622 & 0.529 & 0.665 & 0.960 & 0.806 \\
KaLM-Reranker-Nano-R2 & 786M & 0.603 & 0.891 & 0.580 & 0.568 & 0.661 & 0.957 & 0.741 \\
Horizon multilingual-small & 141M & 0.565 & 0.935 & 0.616 & 0.517 & 0.658 & 0.966 & 0.806 \\
mxbai-rerank-base-v2 & 494M & 0.561 & 0.927 & 0.622 & 0.516 & 0.657 & 0.904 & 0.679 \\
bge-reranker-large & 560M & 0.552 & 0.919 & 0.647 & 0.380 & 0.625 & 0.867 & 0.744 \\
bert-multilingual-msmarco & 167M & 0.561 & 0.850 & 0.550 & 0.529 & 0.622 & 0.928 & 0.685 \\
gte-multilingual-reranker-base & 306M & 0.593 & 0.852 & 0.565 & 0.469 & 0.620 & 0.951 & 0.800 \\
jina-reranker-v2-multilingual & 278M & 0.611 & 0.703 & 0.602 & 0.505 & 0.605 & 0.935 & 0.783 \\
mmarco-mMiniLMv2-L12 & 118M & 0.561 & 0.925 & 0.456 & 0.386 & 0.582 & 0.946 & 0.668 \\
osiria MiniLM-L12-italian & 33M & 0.559 & 0.927 & 0.457 & 0.386 & 0.582 & 0.943 & 0.668 \\
vincolle BERT-italian & 135M & 0.485 & 0.925 & 0.482 & 0.363 & 0.564 & 0.791 & 0.678 \\
\bottomrule
\end{tabular}}
\caption{Rerankers on identical candidate lists, \ndcg{}. ``Public'' is the mean of
the four public benchmarks (NanoBEIR-it, NanoMuPLeR-it, JuriFindIT, MLDR-it). The first stage is BM25 + bge-m3; the control uses Setaccio's
recipe with LightOn-it data. Test A
and B are Nostrano's and in domain for Setaccio and its teacher. The last three rows
include the existing Italian cross-encoders; bge-reranker-v2-m3-italian is a
multilingual model fine-tuned on translated data.}
\label{tab:rerankers}
\end{table}

\textbf{Against models of similar size.} Setaccio has a higher public mean than every
other model up to about 300M parameters, including the two existing monolingual
Italian cross-encoders, and is significantly better than them on most benchmarks; gte-multilingual and jina-v2 are better
on NanoBEIR-it. Against Horizon base, 2.3$\times$ larger, it is on par on the public
benchmarks: worse on NanoBEIR-it ($-0.021$\sig), better on test B ($+0.064$\sig), with
no significant difference elsewhere.

\textbf{Against larger models.} Setaccio is on par with bge-reranker-v2-m3
(4.2$\times$ larger) on EU law and better on test B ($+0.089$\sig), but worse on
NanoBEIR-it, JuriFindIT and MLDR-it. On EU law only Nemotron-3.5-Rerank-1B is
significantly better ($-0.014$\sig); on test B it ties the best model. The models of
0.6--1.7B parameters stay ahead on the general domain (by 0.04--0.08) and, except
Qwen3-Reranker-0.6B, on JuriFindIT (by 0.03--0.10).

\textbf{Data versus recipe.} The control row uses the same base, recipe, number of
queries and matched temperature, with LightOn-it instead of Nostrano; its fair
comparison is v1. v1 is significantly better on NanoMuPLeR-it ($+0.029$), test A
($+0.018$) and test B ($+0.104$), and on par on the other three public benchmarks. The
gains come from the data, not from the recipe. The control, trained on general-domain
data, is not better on NanoBEIR-it (0.574 against 0.572 for v1), so Setaccio's weakness
there does not come from Nostrano's narrow domains.

\textbf{v1 against v2.} The sharper target of v2 changes little: $+0.019$ on JuriFindIT
(not significant in bf16) and differences below 0.01 elsewhere. We release v2 for its
slightly higher mean and robustness, and describe it as on par with v1.

\textbf{Robustness to the first stage.} Repeating the evaluation for Setaccio, the
control and the five strongest other models with BM25 + jina-embeddings-v5-text-small
as first stage leaves the order unchanged; Setaccio's public mean is 0.682.

\textbf{Why JuriFindIT is hard.} Its questions are mostly practical cases (``Giovanni
poisons his neighbour's dog: has he committed a crime?''), where the query describes facts and the
answer is the applicable rule. Truncation is not the main cause: on queries whose
relevant article fits in 480 tokens (117 of 179), the first version of Setaccio scored
0.793 against 0.91 for the best 1--2B models, and on longer ones 0.395 against
0.54--0.59. Nostrano does not contain this query type; even B questions start from the
text of the rule.

\subsection{Speed}

\begin{table}[ht]
\centering
\footnotesize
\begin{tabular}{lrrr}
\toprule
\textbf{Model} & \textbf{Params} & \textbf{GPU pairs/s} & \textbf{CPU s/query} \\
\midrule
Setaccio & 135M & 304 & 7.6 \\
Horizon multilingual-reranker-base & 308M & 294 & 7.9 \\
bge-reranker-v2-m3 & 568M & 208 & 17.4 \\
mxbai-rerank-base-v2 & 494M & 131 & 23.5 \\
Qwen3-Reranker-0.6B & 596M & 83 & 35.8 \\
Nemotron-3.5-Rerank-1B & 1.6B & 70 & -- \\
zerank-1-small & 1.7B & 18 & -- \\
\bottomrule
\end{tabular}
\caption{Speed under equal conditions. GPU: RTX 3090, bf16, the same 5{,}000
query--passage pairs from the benchmarks, batch size 32. CPU: Intel Core i7-14700K
under WSL2, float32, 8 threads, seconds to rerank the 50 candidates of one query,
median of 10 queries, only models up to about 650M. Setaccio's peak GPU memory at
batch 32 is 0.6\,GB.}
\label{tab:speed}
\end{table}

\begin{figure}[t]
\centering
\includegraphics[width=\textwidth]{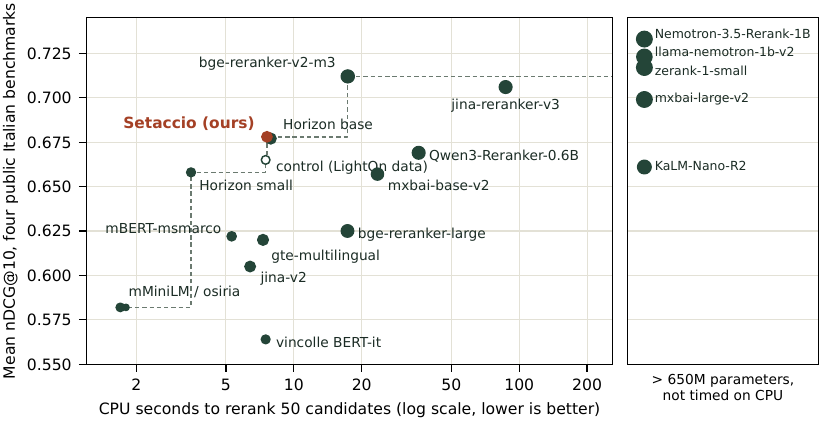}
\caption{Quality against CPU cost for the rerankers of Table~\ref{tab:rerankers}. Marker
area grows with the parameter count. The dashed line is the best public mean reachable
within each CPU budget: Setaccio lies on it, between faster but clearly weaker models and
bge-reranker-v2-m3, which is 2.3$\times$ slower. Models above 650M parameters were not
timed on CPU and are shown on the right by quality only. Setaccio v1 is omitted;
bge-reranker-v2-m3-italian and the osiria MiniLM overlap the models they derive from.}
\label{fig:tradeoff}
\end{figure}

Setaccio is the fastest model with a public mean above 0.66 (Table~\ref{tab:speed}):
2.3$\times$ faster than bge-reranker-v2-m3 on CPU and 1.5$\times$ on GPU, and 4.3$\times$
faster than Nemotron-3.5-Rerank-1B on GPU. The models that are faster on CPU all have a
public mean of 0.658 or lower (1.7--7.3\,s per query). Figure~\ref{fig:tradeoff} puts
quality and CPU cost together.

\subsection{Contamination}
\label{sec:contamination}

We compared the benchmarks with Nostrano's corpus and training queries. A benchmark
document counts as contaminated if at least half of its word 13-grams appear in our
corpus, and a benchmark query counts as touched if it shares a word 8-gram with our A,
B or C training queries.

\begin{table}[ht]
\centering
\footnotesize
\begin{tabular}{lcc}
\toprule
\textbf{Benchmark} & \textbf{Queries touched} & \textbf{Documents contaminated} \\
\midrule
NanoBEIR-it   & 1 / 649 & 0 \\
NanoMuPLeR-it & 0 / 200 & 1 / 10{,}000 \\
JuriFindIT    & 6 / 179 & 295 / 20{,}144 \\
MLDR-it       & 1 / 200 & 1 / 10{,}000 \\
\bottomrule
\end{tabular}
\caption{Overlap between benchmarks and Nostrano. The JuriFindIT documents are
articles of the same codes that are in our corpus, which is expected for national
legislation.}
\label{tab:contamination}
\end{table}

The six touched JuriFindIT queries are hard for every reranker: Setaccio scores 0.29
on them, against 0.29--0.40 for the others we checked. Removing them raises every model
by about 0.011 and does not change the ranking. The EU-law benchmark, where Nostrano
shows its clearest advantage, has no touched query and one contaminated document.

\section{What Did Not Work}
\label{sec:negative}

\subsection{Cheaper reviewers}

Reviewing the training split of B and C with the test reviewer was not affordable, so
we tried to find a cheaper filter. Five models reviewed the B and C test splits with
the same prompt, and we compared their rejections with those of the reference
reviewer, whose objections had been checked by hand (Table~\ref{tab:reviewers}).

\begin{table}[ht]
\centering
\footnotesize
\begin{tabular}{lcccc}
\toprule
\textbf{Reviewer} & \textbf{B recall} & \textbf{B precision} & \textbf{C recall} & \textbf{C precision} \\
\midrule
Claude Haiku 5.5   & 0.09 & 0.09 & 0.48 & 0.55 \\
GPT-6 Luna         & 0.49 & 0.17 & 0.87 & 0.43 \\
GPT-6.1 Terra      & 0.69 & 0.12 & 1.00 & 0.30 \\
MAI Code 2         & 0.51 & 0.21 & 0.93 & 0.43 \\
Inkling 2 Mini (local) & 0.09 & 0.50 & 0.15 & 1.00 \\
\bottomrule
\end{tabular}
\caption{Agreement of cheaper reviewers with the reference reviewer's rejections on
the B (370) and C (228) test splits. On B, Haiku's rejections overlap the reference's
no more than chance; GPT-6.1 Terra rejects 70\% of B and 90\% of C; the local
Inkling model is too lenient. On B, the best recall of any reviewer or pair of
reviewers was about 0.7, at a precision of 0.21 or less.}
\label{tab:reviewers}
\end{table}

None was usable on its own. A cascade for C (a cheap first pass with recall 0.87--0.97,
the reference only on its rejections) was feasible but still costly, and B had no good
first pass. We published train and dev unreviewed, with the estimated error rates of
Table~\ref{tab:review}, which is the common practice for synthetic training sets.

\subsection{The teacher-consistency filter}

Our initial design required the positive to score within 95\% of the best candidate.
On the pilot it removed 40\% of B, and the discard review showed that everything it
removed was correct or acceptable. After the margin rule, the positive is above every kept negative anyway, so
the filter added nothing and we dropped it.

\subsection{A conversational rewriter trained on C}

We fine-tuned Qwen3-0.6B and Qwen3-1.7B with LoRA (rank 16, three epochs) to rewrite
turns 2 and 3 of C into self-contained queries, and measured retrieval with the
rewrites on the 456 dependent test turns (Table~\ref{tab:rewriter}).

\begin{table}[ht]
\centering
\footnotesize
\begin{tabular}{lccc}
\toprule
\textbf{Query used for retrieval} & \textbf{\mrr{}} & \textbf{Recall@10} & \textbf{New words (median)} \\
\midrule
question as asked & 0.174 & 0.336 & 0 \\
previous questions + question (concatenation) & 0.523 & 0.851 & 0 \\
Qwen3-0.6B, no training & 0.187 & 0.366 & 0 \\
Qwen3-0.6B + LoRA on C & 0.419 & 0.608 & 3 \\
Qwen3-1.7B, no training & 0.204 & 0.379 & 0 \\
Qwen3-1.7B + LoRA on C & 0.462 & 0.664 & 4 \\
Qwen 3.8 27B, no training & \textbf{0.627} & \textbf{0.877} & 1 \\
C reference rewrite (oracle) & 0.839 & 0.998 & 5 \\
\bottomrule
\end{tabular}
\caption{Conversational rewriting on the C test (hybrid search of the pipeline).
Training on C helps the small models a lot but does not beat simply concatenating the
history. The reference rewrites were written with the passage in view and add words
from it, which a rewriter that sees only the conversation cannot know.}
\label{tab:rewriter}
\end{table}

LoRA on C improves each small model by more than 0.2 \mrr{}, but neither beats the
free baseline of concatenating the previous questions, while the 27B generator,
untrained, does. The reason is in the data: the reference rewrites add a median of
five stems that are not in the conversation, because they were written with the
passage in view. Small models learn to add such words and invent them (``deliver the
list of products to the INP'' instead of ``deliver the list of documents to the
provincial office''). A second caveat favours concatenation: both passages of a C
conversation come from the same document, so there are no topic switches. We stopped
this line and present C as a benchmark; a training set for rewriting would need
references written without the passage.

\section{Compute}

\begin{table}[ht]
\centering
\footnotesize
\begin{tabular}{lr}
\toprule
\textbf{Stage} & \textbf{GPU-hours (approx.)} \\
\midrule
A and B generation (33{,}617 passages) & 26 \\
C generation (15{,}383 pairs) & 13 \\
Faithfulness judgments & 16 \\
Teacher and embedder selection & 6 \\
Corpus encoding and hybrid search (Qwen3-Embedding-8B) & 2 \\
First stage, bge-reranker-v2-m3 (72{,}231 queries $\times$ 51) & 6 \\
Teacher, Nemotron-3.5-Rerank-8B (72{,}231 queries $\times$ 16) & 41 \\
Relabelling of false negatives & 4 \\
D judgments & 21 \\
\midrule
\textbf{Dataset total} & \textbf{$\approx$135} \\
\midrule
Setaccio training (one run) & 3.2 \\
\bottomrule
\end{tabular}
\caption{Compute on one RTX 3090 (24\,GB), Intel Core i7-14700K, 32\,GB RAM
(27\,GB addressable under WSL2). Wall-clock was longer because the GPU was shared
with other work. The test review and corrections used about US\$15 of LLM API calls
at list prices.}
\label{tab:compute}
\end{table}

The teacher dominates the cost (Table~\ref{tab:compute}). Three engineering choices
mattered more than any hyperparameter: running the cheap filters before the teacher
(72{,}231 instead of 100{,}699 queries, about 16 hours saved), the cascade (15 teacher
candidates instead of 50), and prompt layouts that let the inference server reuse
cached prefixes on a hybrid-attention generator ($+46\%$ throughput on D). Every
stage writes its results to resumable on-disk queues, which made a power cut and
nightly shutdowns harmless.

\section{Limitations}
\label{sec:limitations}

\textbf{One generator.} Queries are cleaner and more regular than real ones, which are
short and contain typos and acronyms. Personas add variety but do not replace real
users.

\textbf{Family overlap.} The generator, the faithfulness judge, the D judge and the
mining embedder are all Qwen models. Evaluating Qwen-family models on Nostrano's test
may overrate them. The teacher and the test reviewer come from other families.

\textbf{Domains.} Encyclopedia articles and national legislation only: no case law,
local administration, procurement, commerce or news, and no practical-case questions,
the query type on which Setaccio is weakest.

\textbf{An easy test collection.} With 33{,}617 passages and synthetic queries the test
is easier than real retrieval (hybrid search finds the positive in the top 20 for 93\%
of pilot queries), consistent with the findings of \citet{rahmani2024synthetic}. Test A
and B are most useful to compare models trained on this data; for absolute claims we
rely on the public benchmarks.

\textbf{Noisy training splits.} About 12\% of B and 27\% of C training records are
estimated to be wrong. D is not reviewed. Teacher scores and D labels are model
outputs, and about 1--2.6\% false negatives remain among the kept negatives.

\textbf{LLM-reviewed test.} The test was reviewed by one LLM, with human checks only
of 30 objections. Errors the reviewer misses can remain.

\textbf{Single runs.} Every model was trained once. Differences of about 0.02 on
benchmarks of 179--200 queries are close to noise, which is why we report bootstrap
intervals and treat non-significant differences as ties.

\textbf{Scope of the comparison.} We compared with one translated dataset at equal
size; a larger translated set, or a mix of both, may give different results. Rerankers
of 4B parameters and more were not evaluated.

\section{Ethics and Licensing}

The source texts are encyclopedia articles and legislation; Wikipedia can name public
figures, and we added no personal data. Personas are generic profiles, not real people.
Wikipedia text is CC BY-SA (the \texttt{20231101} dump is CC BY-SA 3.0, which allows
adaptations under 4.0), and we release text generated from Wikipedia passages under
CC BY-SA 4.0 as a precaution. Normattiva open data is CC BY 4.0; it is not the
authentic text of the law, which only the Gazzetta Ufficiale provides, and every
passage carries its URN and an attribution sentence. Qwen 3.8 is Apache-2.0 with no
restriction on outputs, and Nemotron-3.5-Rerank-8B's licence (OpenMDW-1.1) places no
restriction on its outputs. Whether the weights of a model trained on CC BY-SA text are
an adaptation subject to share-alike is an open legal question; we release Setaccio
under Apache-2.0, as its base model. JuriFindIT is CC BY-NC-SA and was used only for
evaluation.

\textbf{Use of AI tools.} Besides the models described as part of the method, AI
assistants were used for code development and for language editing of this paper.
The author designed the study, made every experimental decision and takes full
responsibility for the content.

\section{Conclusion}

On one consumer GPU and with open-weight models, we built an Italian retrieval dataset
from native text and measured what it is worth against the strongest translated
alternative. At equal model, recipe and size, it trains better retrievers and rerankers
on EU law in three model families and is on par elsewhere. The ablation points to a
practical lesson: the questions alone are worth about as much as good translated data,
and the advantage comes from the work done on the negatives --- a teacher chosen by
measurement, a false-negative margin calibrated on LLM judgments, relabelling instead
of dropping, and raw teacher scores for distillation. A 135M reranker trained only on
this data is on par with the best small multilingual rerankers and faster than them.

Three directions follow from the weak points. Practical-case questions over
legislation would target the clearest gap of both the dataset and the reranker. A
reviewed training split for C, with rewrites written without the passage, would make
the conversations usable for training. And measuring the D decisions against human
labels would turn them from a resource into a validated benchmark.

\section*{Availability}

Dataset (version \texttt{v0}): \url{https://huggingface.co/datasets/enricollen/nostrano}.
Setaccio: \url{https://huggingface.co/enricollen/setaccio-reranker-base}, with an
in-browser demo at \url{https://huggingface.co/spaces/enricollen/Setaccio-demo}.
Pipeline, prompts, evaluation code and result reports:
\url{https://github.com/enricollen/nostrano}. Code and model are released under
Apache-2.0; the dataset under CC BY-SA 4.0 (\texttt{wiki}) and CC BY 4.0
(\texttt{normattiva}).

\appendix

\section{Example Records}

The examples below were generated from the Wikipedia article ``Ballet Society'' and
are translated from Italian for readability.

\begin{itemize}
  \item \textbf{A, specific question:} ``Which institution funded the publication of
  the book on classical technique in 1949?'' The positive passage states that in
  1949 the Ballet Society received a grant from the Rockefeller Foundation to complete
  a book published as \emph{The Classic Ballet}.
  \item \textbf{B, reasoning:} ``Can a family's economic situation prevent a gifted
  student from being admitted?'' The passage says that scholarships were awarded
  regardless of financial constraints; the answer is no.
  \item \textbf{C, conversation:} (1) ``What was the purpose of the Ballet Society in
  1946?'' (2) ``And what financial support did it obtain in 1958?'' (3) ``And how many
  young people benefited from it in 1960?'' The rewrite of turn 2 is ``Which grant did
  the Ballet Society receive in 1958 from the Ford Foundation?''
  \item \textbf{D:} for a question and ten candidates, a distribution over relevance
  grades 0--3 and $P(\text{contains the answer})$ for each candidate, and the
  probability that no candidate other than the positive answers.
\end{itemize}

\section{Datasheet Summary}

\begin{table}[ht]
\centering
\footnotesize
\begin{tabularx}{\textwidth}{@{}lX@{}}
\toprule
\textbf{Question} & \textbf{Answer} \\
\midrule
Motivation & Italian retrieval and RAG models lack native, openly licensed training data with teacher scores, especially for legislation. \\
Composition & 33{,}617 passages; A 59{,}815 and B 12{,}371 queries with a positive, ten negatives and teacher logits; C 7{,}571 conversations; D 9{,}996 queries with ten judged candidates. \\
Collection & Wikipedia dump \texttt{20231101.it}; Normattiva open data, text in force downloaded in 2026. \\
Generation & Qwen 3.8 27B (4-bit, llama.cpp), versioned prompts, 14 personas, JSON-constrained output. \\
Labels & Positives by construction; negatives mined with BM25 + Qwen3-Embedding-8B; scores by Nemotron-3.5-Rerank-8B; D by Qwen 3.8 27B token probabilities. \\
Preprocessing & Cleaning, language filtering, MinHash deduplication, benchmark-document exclusion, filters of Table~\ref{tab:filters}. \\
Splits & By document, shared by the subsets; flagged queries with few negatives never in test. \\
Quality & Test of A, B, C reviewed by an LLM with human check of 30 objections; error rates published; train, dev and D not reviewed. \\
Intended uses & Training and distilling Italian retrievers and rerankers; benchmarking conversational query rewriting and RAG decision modules. \\
Out of scope & Legal advice; absolute retrieval quality claims from test A/B alone; languages other than Italian. \\
Licences & \texttt{wiki} CC BY-SA 4.0, \texttt{normattiva} CC BY 4.0; per-record licence field. \\
Maintenance & Versioned with Hugging Face tags; issues on the GitHub repository. \\
\bottomrule
\end{tabularx}
\caption{Summary in the style of datasheets for datasets \citep{gebru2021datasheets}
and data cards \citep{pushkarna2022datacards}; the full card is on the dataset page.}
\label{tab:datasheet}
\end{table}

\end{document}